\documentclass[journal]{IEEEtran}
\usepackage[noadjust]{cite}   
\usepackage{comment}
\usepackage{amsmath,amssymb,amsfonts}
\usepackage{graphicx}
\usepackage{textcomp}
\usepackage{xcolor}
\usepackage{booktabs}
\usepackage{placeins}
\usepackage{multirow}
\usepackage[hidelinks]{hyperref}  
\usepackage{hyperref}
\usepackage[justification=centering]{caption}
\usepackage{graphicx}
\usepackage{subcaption}
\usepackage{algorithm}
\usepackage{algpseudocode}

\def\BibTeX{{\rm B\kern-.05em{\sc i\kern-.025em b}\kern-.08em
    T\kern-.1667em\lower.7ex\hbox{E}\kern-.125emX}}
\begin{document}

\title{Benchmarking Methods for Linearizing BESS Degradation for Microgrids Optimal Operation \\
}

\author{Masoud~Hajian~Foroushani,~\IEEEmembership{Student Member,~IEEE}
        and~Mostafa~Farrokhabadi,~\IEEEmembership{Senior Member,~IEEE}
\thanks{M. Hajian Foroushani and M. Farrokhabadi are with the Department
of Electrical and Software Engineering, University of Calgary, Calgary, AB, Canada
(e-mail: mostafa.farrokhabadi@ucalgary.ca).}}

\maketitle
\IEEEpeerreviewmaketitle

\begin{abstract}
Battery Energy Storage Systems (BESS) are crucial assets for mitigating uncertainty and enhancing reliability and efficiency in power systems. Microgrids, given their high share of distributed energy resources and tight capital and operational budgets, are among the most reliant systems on BESS. In this context, high-fidelity modeling of BESS degradation and its mutual impacts on microgrid operation is of critical importance. Thus, this paper benchmarks three linearization methods to model a high-fidelity non-linear BESS degradation function and integrate it into the microgrid operation optimization problem. Using data for a real-world campus microgrid, three methods are investigated: post-optimization updating method (POUM), piecewise linearization (PWL), and linearized neural network (LNN). These are integrated into a Mixed-Integer Linear Programming (MILP) operation optimization formulated in two different execution formats: daily and batch. Various operational optimization scenarios are proposed and used to evaluate the trade-off between effectiveness, design complexity, and computational costs of the proposed methods. Results reveal that the BESS degradation modeling approaches achieve near-identical operational performance, supporting the use of computationally cheaper and structurally less-complex POUM.
\end{abstract}


\section{Introduction}

Battery energy storage systems (BESS) deployment has accelerated significantly in recent years, driven by declining battery costs and improvements in energy density. According to a recent International Energy Agency (IEA) report \cite{IEA2024Batteries}, the global installed capacity of BESS in the power sector has exceeded 85 GW and is expected to grow further as technological advancements and cost reductions continue. Moreover, the demand for BESS is continually increasing, given their effectiveness in mitigating operational uncertainty and improving system reliability and efficiency. In particular, BESS have become an indispensable element for microgrids, given these systems' requirements for islanded operation, ancillary services, and local power quality \cite{khalid2021overview}. In addition, the increasing number of AI data centers is expected to drive considerable growth in BESS-equipped microgrid implementations \cite{mohammadi2026grid}. For example, Crusoe and Redwood Materials deployed a 12 MW/63 MWh BESS-equipped microgrid in Sparks, Nevada, which is the largest second-life battery microgrid in North America, to support Crusoe’s AI data center \cite{crusoe2025redwood}.

A significant body of research has examined BESS in planning and operation optimization of microgrids \cite{olivares2014centralized, vankudoth2024shared, papari2017effective, vera2022two}. Most works in this domain fail to consider BESS degradation costs or use simplistic proxies without proper performance evaluation. BESS are expensive power system components and are prone to a premature end of life due to excessive degradation driven by aggressive use. Degradation reduces the usable capacity of BESS, which is measured by the State of Health (SoH) \cite{Berecibar2016}. In this context, methods ignoring BESS degradation are prone to overusing the BESS in favor of short-term profits, resulting in the system's reduced lifetime and profitability. To address this gap, a common approach is to model degradation using depth-of-discharge (DoD)-based cost coefficients, assuming that deeper discharge cycles lead to greater degradation \cite{Cordova2021, Butt2025,Ju2017TwoLayerEMS, Masaud2019BatterySize}. Another common approach employs a degradation cost proportional to total energy throughput. This approach is computationally efficient and thus is widely adopted in the literature \cite{Tascikaraoglu2025,Zhang2023a,Hossain2019EnergyManagement}. While both approaches enable optimizers to make more informed decisions regarding BESS scheduling, they do not explicitly consider the impact of BESS operation on degradation and hence may result in suboptimal BESS lifetime.

Several studies have integrated empirical degradation models into microgrid optimization to explicitly account for the BESS degradation. For example, \cite{seger2023storage} and \cite{Amini2024} present a linear regression model trained based on a detailed nonlinear BESS degradation model, and integrate it into a mixed-integer linear programming (MILP) optimization. The second study also demonstrates that neglecting degradation and thermal effects leads to inaccurate cost estimates. Similarly, \cite{maheshwari2020optimizing} employs a piecewise linear (PWL) approximation of an experimentally derived nonlinear degradation function dependent on state of charge (SoC) and current, and embeds it within a MILP optimal scheduling framework. In addition, \cite{garciavera2020optimization} compares simple cycle-based models with more advanced empirical aging models for both lead-acid and lithium batteries in an isolated hybrid microgrid design using a genetic algorithm (GA), showing that simpler models overestimate BESS lifetime and underestimate system costs. Furthermore, \cite{grimaldi2025wind, grimaldi2024profitability} retain the full nonlinear cycle aging degradation function but address its computational intractability through a post-optimization updating method (POUM). Thus, a fixed degradation coefficient is derived to model the degradation cost using the nonlinear function for each operation interval. Generally, POUM schemes fail to co-optimize degradation and operation of BESS within a unified framework, possibly leading to suboptimal output. This hypothesis is further investigated in the current paper. 

Neural network (NN) approaches have been explored to estimate capacity fade and degradation costs. For example, \cite{Zhao2023} employs a single NN to predict SoH in a microgrid day-ahead operational setting within an iterative framework. Building on this, \cite{Zhao2024} proposes a hierarchical double-NN structure to estimate SoH loss and convert it into degradation costs, achieving operating costs comparable to simpler techniques while enhancing BESS SoH. Despite their effectiveness, NN-based and/or iterative frameworks used for BESS operation and microgrid planning suffer from design complexity and the need for extensive training. On the other hand, the benefits obtained from such complexities remain underexplored.

While the literature covers a wide range of degradation methods, including POUM, PWL approximation, and NN-based techniques, no study has systematically benchmarked these approaches within a practical optimization framework. The operational benefits of computationally intensive methods such as NNs are unclear, and on the other hand, the operational fidelity of simpler POUM methods is questionable. In view of this critical gap, this study develops and compares three distinct degradation modeling approaches within a MILP-based daily operational optimization using a realistic campus microgrid testbed. Additionally, PWL and linearized NN (LNN) frameworks are evaluated under both daily and batch optimization horizons to assess the impact of the optimization window on operation cost and BESS utilization. Thus, the main contribution of this work are as follows:

\begin{itemize}
    \item A systematic benchmark of degradation integration methods under identical operating conditions;
    \item An analytical bound on the accuracy lost by using the POUM method;
    \item A quantitative comparison of the relative importance of degradation modeling fidelity and optimization horizon.
\end{itemize}

The remainder of this paper is organized as follows: Section II presents the battery degradation modeling, Section III describes the problem formulation, Section IV derives analytical bounds on the performance of the POUM, Section V discusses the optimization setup and numerical results, and Section VI concludes the paper. 

\section{Battery Degradation Modeling and Integration}
\label{sec:bess_degradation}

The fidelity of the BESS degradation model affects the BESS operation profile, useful lifetime, and consequently the system economics. This study ignores the BESS calendric-age and adopts a cycle-aging degradation experimental model proposed in \cite{grimaldi2025wind}, which in turn builds upon \cite{Xu2018}. The cycle-aging degradation model is shown by the solid line in Fig.~\ref{fig:degradation}. Subsequently, three approaches are developed to incorporate this model into the MILP framework of a realistic microgrid optimal dispatch. Thus, this Section introduces the original nonlinear degradation model, followed by the three approaches for integrating it into the MILP framework.

\subsection{Cycle-Aging Degradation Model}

The remaining BESS capacity as a function of cumulative cycling is represented using the following ninth order polynomial adopted from~\cite{grimaldi2025wind} and \cite{Xu2018}:

\begin{equation}
\begin{aligned}
C&\!\left(N_{\textrm{cum},d}^{\text{cyc}}\right) =\; 100 \\
&- 5.613\!\times\!10^{-32} (N_{\textrm{cum},d}^{\text{cyc}})^{9}
+ 3.121\!\times\!10^{-27} (N_{\textrm{cum},d}^{\text{cyc}})^{8} \\
&- 6.353\!\times\!10^{-23} (N_{\textrm{cum},d}^{\text{cyc}})^{7}
+ 6.63\!\times\!10^{-19} (N_{\textrm{cum},d}^{\text{cyc}})^{6} \\
&- 3.987\!\times\!10^{-15} (N_{\textrm{cum},d}^{\text{cyc}})^{5}
+ 1.435\!\times\!10^{-11} (N_{\textrm{cum},d}^{\text{cyc}})^{4} \\
&- 3.07\!\times\!10^{-8} (N_{\textrm{cum},d}^{\text{cyc}})^{3}
+ 3.746\!\times\!10^{-5} (N_{\textrm{cum},d}^{\text{cyc}})^{2} \\
&- 2.77\!\times\!10^{-2}\, N_{\textrm{cum},d}^{\text{cyc}} .
\end{aligned}
\label{eq:cycle-aging}
\end{equation}

\noindent where $C(\cdot)$ denotes the remaining BESS capacity in percentage and $N_{\textrm{cum}, d}^{\text{cyc}}$ is the cumulative number of equivalent full cycles up to day d, with $d \in \mathcal{D}$, where $\mathcal{D}$ denotes the set of all days in a year. Note that for the sake of computational tractability, the impact of BESS cycling on the battery's SoH is updated daily, while this optimization interval is hourly. Tracking the hourly degradation requires 24-fold more variables and constraints, which would significantly increase the computational burden. The hypothesis, while untested in this paper, is that the BESS degradation is a slow process and thus tracking it at the end of each operation day should not result in a numerically meaningful inaccuracy. It should be emphasized that the operational scheduling problem remains hourly, as discussed in Section~\ref{sec:framework}. The daily equivalent full cycles and cumulative cycles up to day d are calculated from the BESS energy throughput as follows:

\begin{equation}
N_d^{\text{cyc}}
=
\frac{
\displaystyle
\sum_{h \in \mathcal{H}}
\left( P^{\text{ch}}_{d,h} + P^{\text{dis}}_{d,h} \right)\, \Delta h
}
{2 E^{\text{rated}}}
\label{eq:cycle-calculation}
\end{equation}

\begin{equation}
N_{\textrm{cum},d}^{\text{cyc}}
=
\sum_{\tau=1}^{d} N_{\tau}^{\text{cyc}} .
\label{eq:cumulative-cycle-calculation}
\end{equation}

\noindent where $\mathcal{H}$ is the set of hourly time intervals in day $d$ in daily mode of optimization. In addition,   $P^{\text{ch}}_{d,h}$ and $P^{\text{dis}}_{d,h}$ are the BESS charging and discharging powers in MW respectively, $\Delta h$ is the duration of each time interval, and $E^{\text{rated}}$ is the rated BESS energy capacity in MWh.

\subsection{Integration Model 1: POUM}
\label{sec:poum}

In this method, the BESS degradation coefficient is not updated within the hourly optimization problem. Instead, the hourly optimization is solved first using the degradation coefficient passed forward from the previous day. After the daily operation is completed, the total throughput is used to update the cumulative equivalent cycles, remaining capacity, and degradation coefficient for the next day.

This framework avoids introducing additional degradation-related variables and nonlinear aging constraints inside the hourly optimization model. Therefore, POUM keeps the computational efficiency of the optimization while penalizing the excessive utilization of the BESS. However, given that the degradation coefficient used during a day is based on its previous day's update, the method may not accurately reflect intra-day changes in the degradation cost. The workflow of the proposed POUM  approach is summarized in Algorithm~\ref{alg:poum}. The corresponding mathematical formulation is presented below.

After solving the hourly scheduling problem for day $d$, the total daily BESS energy throughput is computed as follows:

\begin{equation}
\Theta_{d}^{\text{tot}}
=
\sum_{h \in \mathcal{H}}
\left( P^{\text{ch}}_{d,h} + P^{\text{dis}}_{d,h} \right)\Delta h .
\label{eq:daily-throughput}
\end{equation}

\noindent The daily capacity loss is then obtained as follows:

\begin{equation}
\Delta C_d =  C_{d-1} - C_d,
\label{eq:daily-capacity-degradation}
\end{equation}

\noindent where $C_d$ and $C_{d-1}$ are the BESS remaining capacities at the end of days $d$ and $d-1$, respectively. The degradation coefficient is calculated as follows:

\begin{equation}
\xi_{d}^{\text{deg}} =
\frac{\Delta C_d \cdot E^{\text{rated}}}
{100 \cdot \Theta_{d}^{\text{tot}}}
\, C^{\text{penalty}},
\label{eq:degradation-coefficient}
\end{equation}

\noindent where $\xi_{d}^{\text{deg}}$ is the degradation cost coefficient in \$/MWh of throughput, and $C^{\text{penalty}}$ is the monetized penalty associated with BESS capacity loss. This penalty is defined as follows:

\begin{equation}
C^{\text{penalty}}
=
\frac{\text{BESS CAPEX} \times \text{C-rate}}
     {L_{\text{expected}}},
\label{eq:penalty-cost}
\end{equation}

\noindent where BESS CAPEX is the capital cost of the storage system, C-rate is the rated charge/discharge rate of the battery, and $L_{\text{expected}}$ is the BESS lifetime, assumed to be 15 years~\cite{grimaldi2025wind}.

\begin{figure}[t!]
    \centering
    \includegraphics[width=0.75\columnwidth]{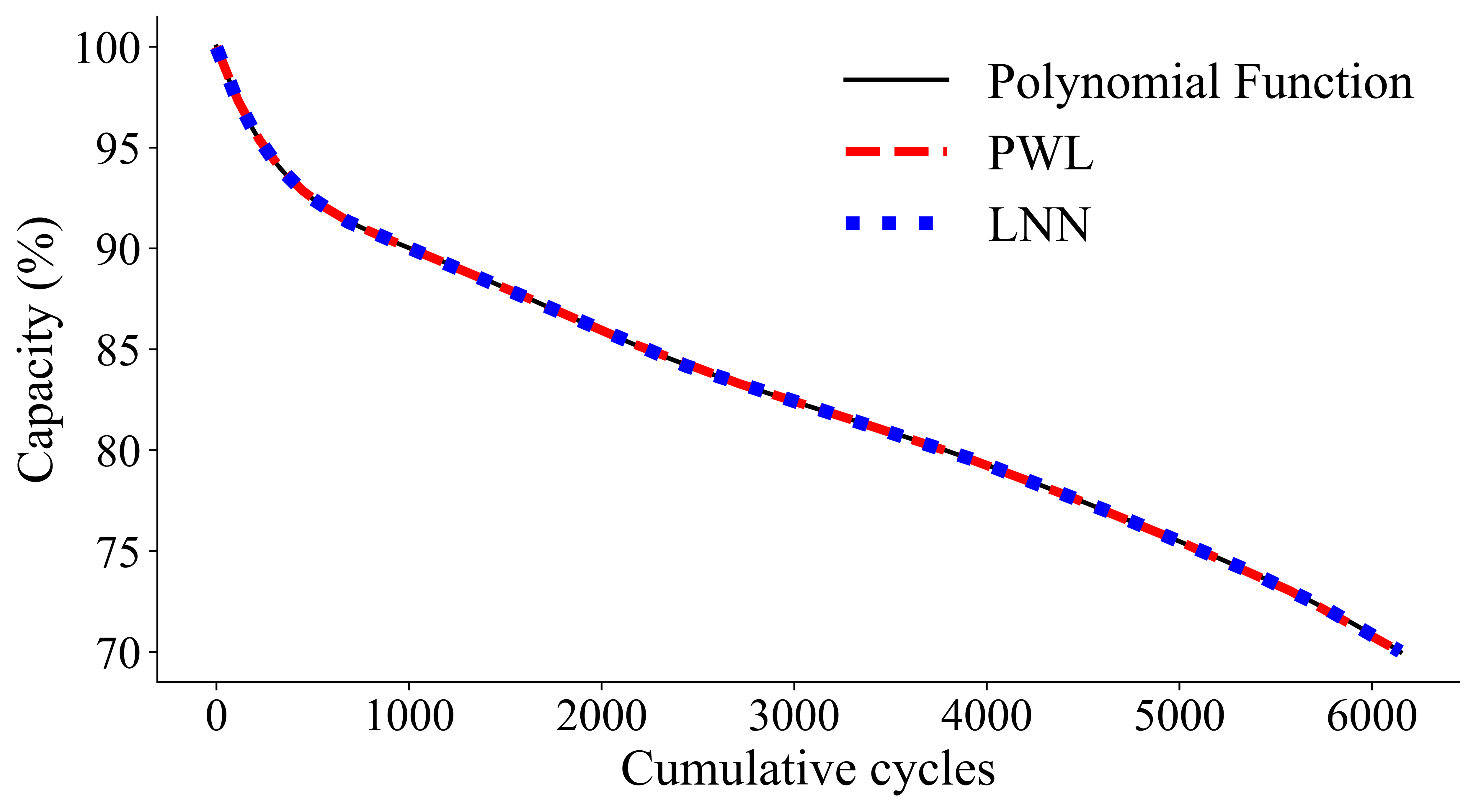}
    \caption{Actual Battery Degradation Curve vs LNN and PWL \cite{grimaldi2025wind, Xu2018}.}
    \label{fig:degradation}
\end{figure}

\subsection{Integration Model 2: PWL}

\begin{algorithm}[!t]
\caption{POUM for BESS Degradation}
\label{alg:poum}
\begin{algorithmic}[1]

\State \textbf{Input:}
$C_{d-1}$,
$N^{\mathrm{cyc}}_{\mathrm{cum},d-1}$,
$\xi^{\mathrm{deg}}_{d-1}$,
$E^{\mathrm{rated}}$

\State \textbf{Output:}
Updated degradation coefficient $\xi^{\mathrm{deg}}_{d}$

\State Solve hourly optimization for $h \in \mathcal{H}$ using fixed coefficient $\xi^{\mathrm{deg}}_{d-1}$

\State Obtain $P^{\mathrm{ch}}_{d,h}$ and $P^{\mathrm{dis}}_{d,h}$ for all $h \in \mathcal{H}$

\State Compute $\Theta^{\mathrm{tot}}_{d}
=
\sum_{h \in \mathcal{H}}
\left(P^{\mathrm{ch}}_{d,h}+P^{\mathrm{dis}}_{d,h}\right)\Delta h$

\State Compute $N^{\mathrm{cyc}}_{d}
=
\dfrac{\Theta^{\mathrm{tot}}_{d}}{2E^{\mathrm{rated}}}$

\State Update $N^{\mathrm{cyc}}_{\mathrm{cum},d}
=
N^{\mathrm{cyc}}_{\mathrm{cum},d-1}
+
N^{\mathrm{cyc}}_{d}$

\State Evaluate end-of-day capacity using nonlinear degradation curve $C_d = C\!\left(N^{\mathrm{cyc}}_{\mathrm{cum},d}\right)$

\State Compute $\Delta C_d = C_{d-1} - C_d$

\State Compute daily degradation cost $C^{\mathrm{deg}}_{d}
=
\xi^{\mathrm{deg}}_{d-1}
\Theta^{\mathrm{tot}}_{d}$

\State Update degradation coefficient $\xi^{\mathrm{deg}}_{d}
=
\dfrac{\Delta C_d\,E^{\mathrm{}}}
{100\,\Theta^{\mathrm{tot}}_{d}}
\,C^{\mathrm{penalty}}$

\State Pass $\xi^{\mathrm{deg}}_{d}$ to the optimization of day $d+1$

\end{algorithmic}
\end{algorithm}

In this approach, a PWL approximation of (\ref{eq:cycle-aging}) using 18 linear segments is presented. The choice of 18 segments is based on a trial-and-error process to balance model complexity and accuracy. To improve the approximation accuracy, the segments are distributed non-uniformly. Thus, 9 segments with equal length are allocated to the cycle range of 0--1000, where the degradation curve shows a nonlinear behavior and therefore requires more segments to achieve an accurate estimate. The remaining 9 segments are allocated to the range of 1000--6147 cycles in equal length, where the degradation curve becomes comparatively smoother and can be accurately represented using fewer segments. The BESS remaining capacity at each breakpoint $b_k$ is evaluated using (\ref{eq:cycle-aging}), with the first and last breakpoints being the initial and ending battery capacity, respectively. Note that the number of breakpoints is one more than the number of segments. Thus, the slope of segment $k$ is computed as follows:

\begin{equation}
s_k = \frac{C(b_{k+1}) - C(b_k)}{b_{k+1} - b_k}, \qquad k = 0, \ldots, 17
\label{eq:pwl-slope}
\end{equation}
where $C(.)$ is the same function as the one introduced in (\ref{eq:cycle-aging}). The resulting approximation is depicted by a dashed line in Fig.~\ref{fig:degradation}. As it can be seen from this figure, the PWL approximation fits well to the nonlinear function, achieving the mean absolute percentage error (MAPE) of 0.031\%.

To embed this PWL function into a MILP framework, a binary variable $z_{d,k}$ is used for segment $k$ in day $d$. Exactly one segment is active per optimization interval each day, therefore:

\begin{equation}
\sum_{k=0}^{17} z_{d,k} = 1 \qquad \forall\, d
\label{eq:pwl-z-sum}
\end{equation}

\noindent In addition, a continuous segment offset variable $x_{d,k}$ is introduced to calculate the number of daily cycles. The segment offset is bounded by the segment width $w_k = b_{k+1} - b_k$ via the Big-M method~\cite{hillier2021}:

\begin{equation}
0 \le x_{d,k} \le w_k\, z_{d,k} \qquad \forall\, d,\, k
\label{eq:pwl-xseg-bound}
\end{equation}

\noindent Finally, the cumulative cycle count and the remaining capacity during the day $d$ are then calculated as follows:

\begin{equation}
N_{\textrm{cum},d}^{\text{cyc}} = \sum_{k=0}^{17} \left( b_k\, z_{d,k} + x_{d,k} \right) \qquad \forall\, d
\label{eq:pwl-cycles}
\end{equation}

\begin{equation}
C_d = \sum_{k=0}^{17} \left( C(b_k)\, z_{d,k} + s_k\, x_{d,k} \right) \qquad \forall\, d
\label{eq:pwl-capacity}
\end{equation}

\noindent where $N_{\textrm{cum},d}^{\text{cyc}}$ is calculated by (\ref{eq:cycle-calculation}) and (\ref{eq:cumulative-cycle-calculation}), enforcing a continual increase in the cumulative cycles. $C_d$ is the resulting PWL model of the cycle-aging degradation model presented in (\ref{eq:cycle-aging}).

\subsection{Integration Model 3: LNN}

The nonlinear polynomial in~\eqref{eq:cycle-aging} is approximated by a single-hidden-layer NN with 64 neurons and ReLU activation functions. Thus, 1,000,000 training samples were generated over the cumulative cycle range of 0--6147. To improve the approximation accuracy in the more nonlinear region of the degradation curve, the training samples were distributed non-uniformly: 60\% were generated over 0--1000 cycles, 25\% over 1000--3000 cycles, and the remaining 15\% over 3000--6147 cycles. Additional anchor samples were included near the beginning and end of the cycle range to improve the approximation accuracy at the boundaries. Since the objective is to approximate the known closed-form polynomial in~\eqref{eq:cycle-aging}, rather than to learn an unknown mapping or generalize to unseen data, the neural network is trained using all generated samples without a train--test split. Furthermore, given the relatively low complexity of the regression task, no significant effort was put into tuning the hyperparameters of the network; the selected hyperparameters are reported in Table~\ref{tab:nn-normalization}.

The network takes $N_{\mathrm{cum},d}^{\mathrm{cyc}}$ as input and outputs the remaining BESS capacity $C_d$. The input is normalized as

\begin{equation}
\tilde{x} = \frac{N_{\mathrm{cum},d}^{\mathrm{cyc}}}{X_{\mathrm{scale}}},
\label{eq:nn-normalize-input}
\end{equation}

\noindent where $X_{\mathrm{scale}}=6{,}147.00$ is the maximum cumulative cycle count observed across the training dataset, ensuring the normalized input stays within $[0,1]$. The pre-activation output of neuron $i$ is computed as follows:

\begin{equation}
h_{d,i} = w^{(1)}_{i,1}\tilde{x} + b^{(1)}_i,
\label{eq:nn-hidden-preactivation}
\end{equation}

\noindent where $w^{(1)}_{i,1}$ and $b^{(1)}_i$ are the trained input-layer weight and bias of neuron $i$, respectively. To embed the NN within the MILP, the ReLU activation is linearized using binary variables $\delta_{d,i}$ and the Big-M method, applied for each day $d$ and neuron $i=1,\ldots,64$:

\begin{align}
\hat{h}_{d,i} &\ge 0 \label{eq:relu-c1}\\
\hat{h}_{d,i} &\ge h_{d,i} \label{eq:relu-c2}\\
\hat{h}_{d,i} &\le h_{d,i} + M_i\left(1-\delta_{d,i}\right) \label{eq:relu-c3}\\
\hat{h}_{d,i} &\le M_i\,\delta_{d,i} \label{eq:relu-c4}
\end{align}

\noindent where $\hat{h}_{d,i}$ is the post-ReLU activation of neuron $i$, and $M_i$ is a neuron-specific Big-M value computed as follows:


\begin{equation}
M_i = 1.5\left(|w^{(1)}_{i,1}|\cdot\tilde{x}_{\max} + |b^{(1)}_i|\right),
\label{eq:nn-bigm}
\end{equation}

\noindent with $\tilde{x}_{\max}=1.0$ being the maximum normalized input. The choice of the coefficient $1.5$ is arbitrary; it meets the Big-M criteria of not being too small such that the constraint is not satisfied and not being too large such that the solver struggles to converge. Finally, the remaining BESS capacity is obtained in closed form as follows:

\begin{equation}
C_d = \sigma_C \left( \sum_{i=1}^{64} w^{(2)}_{1,i}\hat{h}_{d,i} + b^{(2)} \right) + \mu_C,
\label{eq:nn-capacity-output}
\end{equation}

\noindent where $w^{(2)}_{1,i}$ and $b^{(2)}$ are the trained output layer weights and bias, respectively, and $\mu_C$ and $\sigma_C$ denote the mean and standard deviation of the capacity values used for output normalization. The trained network achieves a MAPE of 0.021\%, demonstrated by the overlapping trajectories in Fig.~1.

\section{Microgrid Optimal Operation Framework}
\label{sec:framework}

\subsection{Data}
\begin{figure*}[t!]
    \centering

    \begin{subfigure}[b]{0.3\textwidth}
        \centering
        \includegraphics[width=\textwidth]{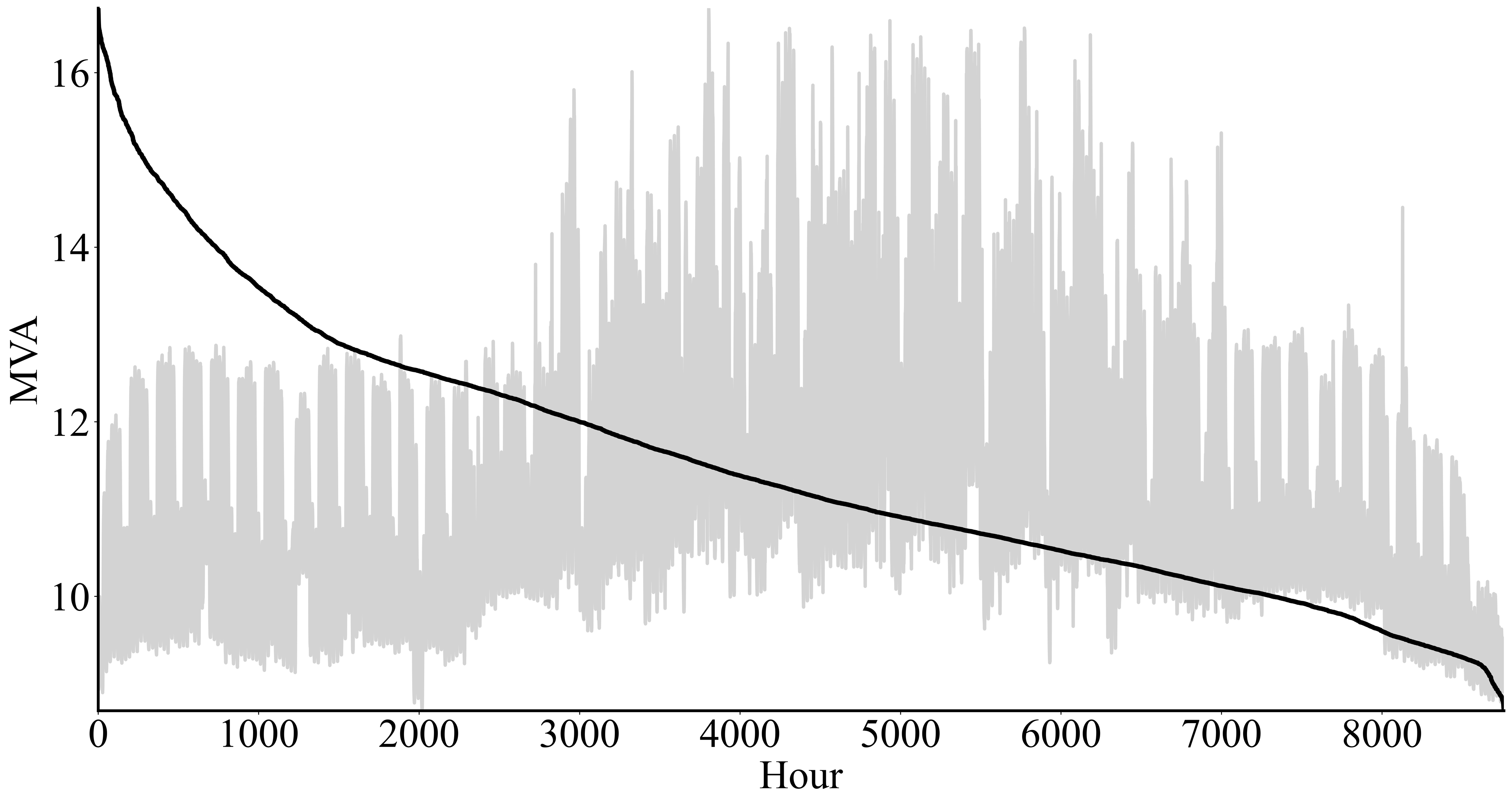}
        \caption{Load profile.}
        \label{fig:load_duration}
    \end{subfigure}
    \hfill
    \begin{subfigure}[b]{0.3\textwidth}
        \centering
        \includegraphics[width=\textwidth]{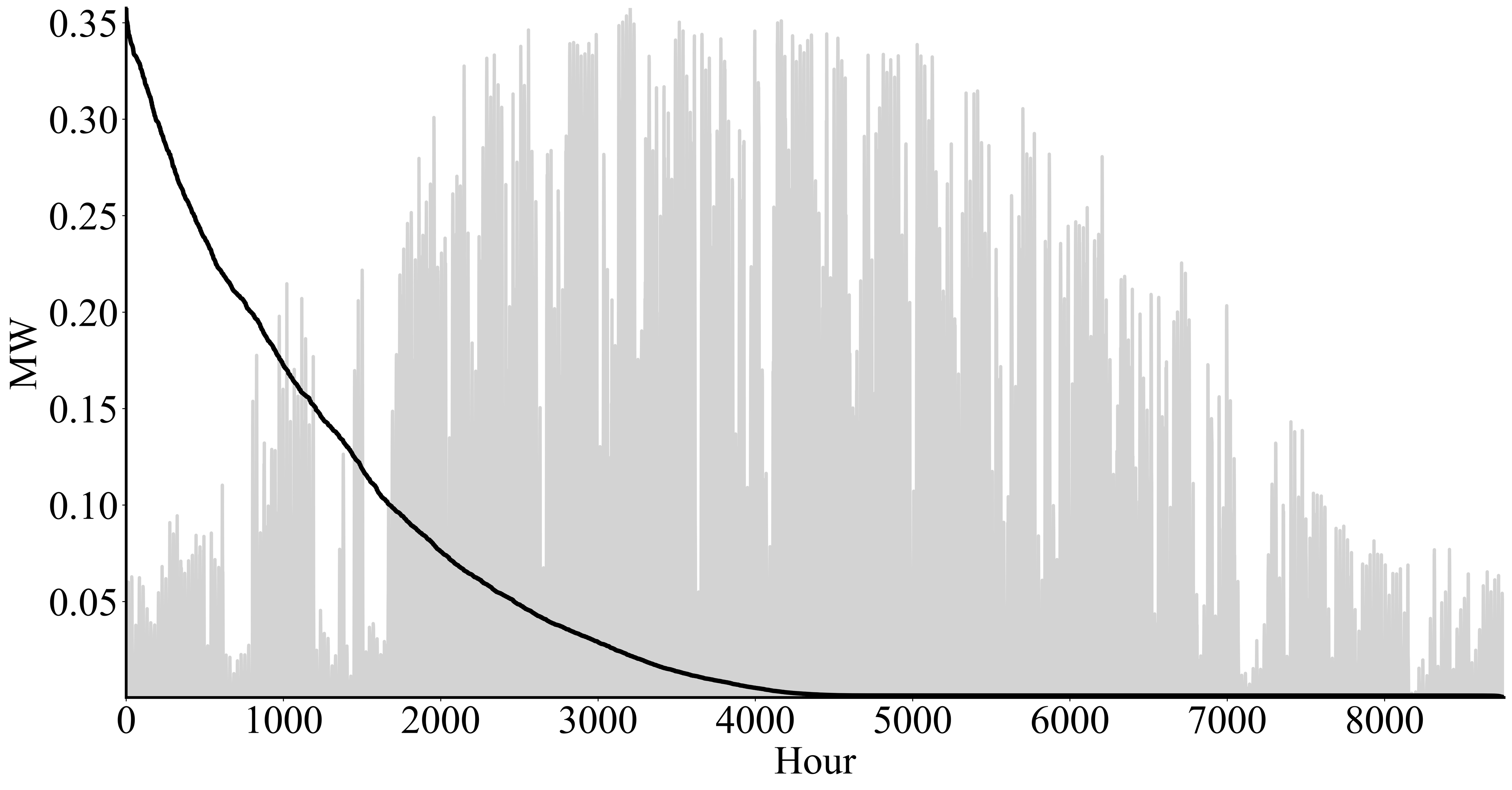}
        \caption{PV profile.}
        \label{fig:pv_duration}
    \end{subfigure}
    \hfill
    \begin{subfigure}[b]{0.3\textwidth}
        \centering
        \includegraphics[width=\textwidth]{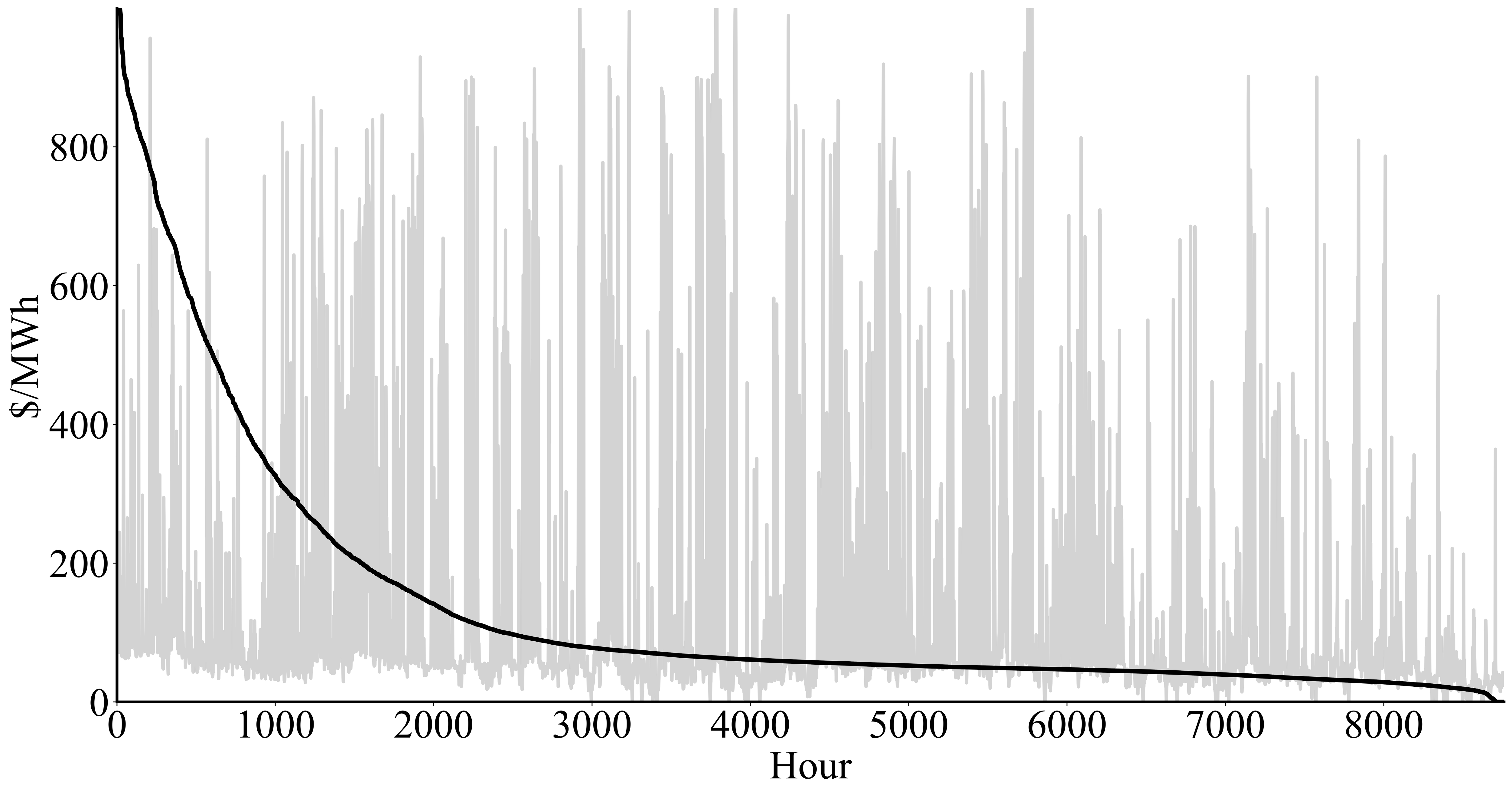}
        \caption{Price profile.}
        \label{fig:pool_price_duration}
    \end{subfigure}
    \captionsetup{justification=centering}
    \caption{Real-world load, PV, and price data used in the study; solid black lines represent the profiles' duration curves.}
    \label{fig:duration}
\end{figure*}

Without loss of generality, the frameworks are evaluated using realistic data from the University of Calgary campus microgrid and the Alberta electricity market \cite{Foroushani2025}. The campus network power flow constraints are not taken into account. The campus electrical load profile and its corresponding load duration curve are presented in Fig.~\ref{fig:load_duration}, showing a peak demand of approximately 16.7~MW. The PV generation profile and its duration curve are shown in Fig.~\ref{fig:pv_duration}, where the maximum PV output reaches approximately 0.35~MW. Fig.~\ref{fig:pool_price_duration} presents the Alberta electricity pool price and its duration curve, illustrating the significant price volatility of the market, with hourly prices ranging from nearly 0/MWh to approximately 1000/MWh. Together, these datasets provide realistic operating conditions for evaluating the proposed energy management framework. The billing components and parameters, along with the BESS and PV cost parameters, can be found in \cite{Foroushani2025}.

\subsection{Objective Function}

The objective function minimizes the total microgrid operational cost over the 15-year horizon, as follows:

\begin{equation}
\min \quad \mathcal{O} = \sum_{y \in \mathcal{Y}} \sum_{d \in \mathcal{D}} \left[ C^{\text{CHP}}_{y,d} + C^{\text{O\&M}}_{y,d} + C^{\text{b}}_{y,d} - C^{\text{s}}_{y,d} + C^{\text{deg}}_{y,d} \right]
\label{eq:objective_function}
\end{equation}

\noindent here $d \in \mathcal{D}$ is the index of each optimization day, and $y \in \mathcal{Y}$ is the index of each year in the optimization horizon. $C^{\text{CHP}}_{d}$ is the CHP generation cost, $C^{\text{O\&M}}_{d}$ is the PV operation and maintenance (O\&M) costs, $C^{\text{b}}_{d}$ is the cost of purchasing electricity from the grid, $C^{\text{s}}_{d}$ is the profit earned by selling electricity to the grid, and $C^{\text{deg}}_{d}$ is the BESS degradation cost. Note that all these components are the daily costs and are defined as follows:

\begin{equation}
C^{\text{CHP}}_{d}
=
\sum_{h \in \mathcal{H}}
P^{\text{CHP}}_{h} \times \mathrm{H}_{h}
\label{eq:cost_chp}
\end{equation}

\begin{equation}
C^{\text{O\&M}}_{d} = \sum_{h \in \mathcal{H}} P^{\text{PV}}_{h} \times c^{\text{PV}}
\label{eq:cost_om}
\end{equation}

\begin{equation}
C^{\text{s}}_{d}
=
\sum_{h \in \mathcal{H}}
P^{\text{s}}_{h} \times \alpha_{\text{pp},h}
\label{eq:cost_sell}
\end{equation}

\begin{equation}
C_{d}^{\text{b}}
=
\sum_{h \in \mathcal{H}}
C_{h}^{\prime\,\text{b}}
+
C_{d}^{\prime\prime\,\text{b}}
\label{eq:cost_buy}
\end{equation}

\noindent In \eqref{eq:cost_chp}, $P^{\text{CHP}}_{h}$ is the CHP plant output in MW and $\mathrm{H}_h$ is its heat rate in \$/MWh. In \eqref{eq:cost_om}, $c^{\text{PV}}$ is the O\&M cost of PV in \$/MWh and $P^{\text{PV}}_{h}$ is the PV output in MW. In \eqref{eq:cost_sell}, $P^{\text{s}}_{h}$ is the power exported to the grid in MW and $\alpha_{\text{pp},h}$ is the electricity pool price in \$/MWh. In \eqref{eq:cost_buy}, $C_{h}^{\prime\,\text{b}}$ and $C_{d}^{\prime\prime\,\text{b}}$ represent the hourly and daily electricity purchase costs, respectively. Daily electricity cost includes facility charge and hourly electricity cost components includes electricity pool price, time of use electricity price and local access fees. More details on the cost modeling are provided in our previous work \cite{Foroushani2025}. Finally, the daily degradation cost, $C^{\mathrm{deg}}_{d}$, is calculated as follows:

\begin{equation}
C^{\mathrm{deg}}_{d}
=
\xi_{d}^{\mathrm{deg}}
\Theta_{d}^{\mathrm{tot}},
\label{eq:degradation_cost}
\end{equation}

\noindent The total BESS energy throughput, $\Theta_{d}^{\mathrm{tot}}$, and the degradation coefficient, $\xi_{d}^{\mathrm{deg}}$, are described by \eqref{eq:daily-throughput} and \eqref{eq:degradation-coefficient}. 

\begin{table}[t]
\caption{Neural Network Training Parameters}
\label{tab:nn-normalization}
\centering
\begin{tabular}{ll}
\toprule
\textbf{Parameter} & \textbf{Value} \\
\midrule
Hidden neurons              & 64                \\
Activation function         & ReLU              \\
Training epochs             & 500               \\
Training set size           & 100\%             \\
Batch size                  & 512               \\
Learning rate               & $3\times10^{-3}$  \\
LR reduction factor         & 0.5               \\
Weight decay                & $1\times10^{-5}$  \\
Input scale ($X_{\mathrm{scale}}$)      & 6147.00           \\
Output mean ($\mu_C$)                   & 88.9289           \\
Output std.\ dev. ($\sigma_C$)          & 6.9948            \\
\bottomrule
\end{tabular}
\end{table}

\subsection{Operational Constraints}

The problem operational constraints are conventional and described in \cite{Foroushani2025}. Considering this work's focus on SoH, the BESS constraints are presented in this subsection, and are as follows:

\begin{equation}
E^{\mathrm{stored}}_{h}
=
E^{\mathrm{stored}}_{h-1}
+
\left(
\eta \times P^{\mathrm{ch}}_{h}
-
\frac{P^{\mathrm{dis}}_{h}}{\eta}
\right)
\label{eq:energy_update}
\end{equation}

\begin{equation}
I^{\text{ch}}_{h} + I^{\text{dis}}_{h} \leq 1
\label{eq:charging_discharging_limit}
\end{equation}

\begin{equation}
P^{\text{ch}}_{h} \leq I^{\text{ch}}_{h} \times P^{\text{ch,max}}
\label{eq:charging_limit}
\end{equation}

\begin{equation}
P^{\text{dis}}_{h} \leq I^{\text{dis}}_{h} \times P^{\text{dis,max}}
\label{eq:discharging_limit}
\end{equation}

\noindent where $\eta$, and $E^{\mathrm{stored}}_{h}$ are efficiency and stored energy of BESS. In addition, $I^{\text{ch}}_{h}$ and $I^{\text{dis}}_{h}$ are the binary variables indicating charging and discharging modes. Furthermore, $P^{\text{ch,max}}$ and $P^{\text{dis,max}}$ are the corresponding BESS rated powers. In addition, constraints~\eqref{eq:energy-lower-bound} and~\eqref{eq:energy-upper-bound} restrict the energy of the BESS such that stored energy does not exceed the operational limits. 

\begin{equation}
E_{h}^{\mathrm{stored}}
\ge
0.1\,E^{\mathrm{rated}}
\frac{C_{d}}{100},
\label{eq:energy-lower-bound}
\end{equation}

\begin{equation}
E_{h}^{\mathrm{stored}}
\le
0.9\,E^{\mathrm{rated}}
\frac{C_{d}}{100},
\label{eq:energy-upper-bound}
\end{equation}

To limit excessive capacity use and to distribute the capacity budget evenly throughout the entire optimization horizon, the following constraint enforces a maximum of 2\% annual capacity loss, consistent with the assumed 15-year BESS lifetime:

\begin{equation}
\sum_{d=1}^{365} \left(C_{d-1} - C_d \right) \leq 2
\label{cons:capacity_total_degradation}
\end{equation}
\noindent
where \( C_0 \) is the capacity at the beginning of the year.

\subsection{Batch vs.\ Daily Optimization}

The paper studies the optimization problem executed in a daily and batch format. In the daily optimization mode, the MILP is solved one day at a time over the operation horizon. At the end of each day, the BESS remaining capacity is updated and carried forward as an input to the next day's problem, as described in Section~\ref{sec:bess_degradation}.  On the other hand, the batch optimization solves the problem presented in this section over the entire planning horizon. Consequently, solving the problem in the batch mode is computationally intensive, and thus the problem presented here is solved on a year-by-year basis. The batch mode is included for comparison and to establish an upper bound on optimization performance. 

\section{Analytical Evaluation of POUM Error}
\label{sec:poum_analysis}

This section bounds the error in POUM's degradation charge for a given dispatch and the additional cost of the error against the nonlinear model of \eqref{eq:cycle-aging}.

\subsection{Daily Cycling Limit}

Assuming nonnegative charging and discharging powers, the BESS daily energy throughput upper bound is:
\begin{equation}
\Theta^{\text{tot}}_d
\leq P^{\max}\sum_{h\in\mathcal{H}}\Delta h
= (24\,\mathrm{h})P^{\max}.
\label{eq:daily-throughput-bound}
\end{equation}
Thus, by \eqref{eq:cycle-calculation} and
\eqref{eq:daily-throughput-bound},
\begin{equation}
\begin{aligned}
N^{\text{cyc}}_d
&\leq \frac{(24\,\mathrm{h})P^{\max}}{2E^{\text{rated}}}\\
&=(12\,\mathrm{h})\times\text{C-rate}
\triangleq N^{\text{cyc}}_{\max},
\end{aligned}
\label{eq:daily-cycle-bound}
\end{equation}
Note that the energy balance \eqref{eq:energy_update},
stored energy limits \eqref{eq:energy-lower-bound}--\eqref{eq:energy-upper-bound},
and annual degradation limit \eqref{cons:capacity_total_degradation}
may further restrict cycling.

\subsection{Error in the Degradation Coefficient}

Let $N=N^{\text{cyc}}_{\text{cum},d-1}$ be the cumulative cycle count
at the start of day $d$. Assume $C^{\text{penalty}}>0$ and that
the polynomial $C(N)$ satisfies $dC/dN<0$ on $[0,6147]$.
For positive throughput, substituting
$\Theta^{\text{tot}}_d=2E^{\text{rated}}N^{\text{cyc}}_d$ and
\eqref{eq:daily-capacity-degradation} into
\eqref{eq:degradation-coefficient} gives
\begin{equation}
\xi^{\text{deg}}_d
=\frac{C^{\text{penalty}}}{200}
  \frac{\Delta C_d}{N^{\text{cyc}}_d}
=\frac{C^{\text{penalty}}}{200}
  \overline{\left|\frac{dC}{dN}\right|}_d ,
\label{eq:xi-avg}
\end{equation}
where the overbar denotes the average over
$[N,N+N^{\text{cyc}}_d]$. At initialization
($N^{\text{cyc}}_0=0$) and after idle days, we assume the
limiting value of \eqref{eq:xi-avg}, using the slope magnitude
at the current cycle count. Thus, for a given positive throughput, POUM uses
$\xi^{\text{deg}}_{d-1}$ in place of $\xi^{\text{deg}}_d$
in \eqref{eq:degradation_cost}. The relative error in the
degradation charge can be computed as follows:
\begin{equation}
\varepsilon_d=
\frac{|\xi^{\text{deg}}_{d-1}-\xi^{\text{deg}}_d|}
     {\xi^{\text{deg}}_d}.
\label{eq:poum-relative-error}
\end{equation}

Take the extrema below over
$[N-N^{\text{cyc}}_{\max},N+N^{\text{cyc}}_{\max}]
\cap[0,6147]$, which contains both days' cycle intervals
by \eqref{eq:daily-cycle-bound}.
By the mean value theorem, the slope magnitude at a distance
$t$ from $N$ differs from that at $N$ by at most
$t\max|d^2C/dN^2|$. Averaging on each side of $N$ replaces
$t$ by half the respective interval length. Applying the
triangle inequality and taking the lower bound of the current day's average as $\min|dC/dN|>0$ yields
\begin{equation}
\begin{aligned}
\varepsilon_d
&\leq \frac{N^{\text{cyc}}_{d-1}+N^{\text{cyc}}_d}{2}
      \frac{\max|d^2C/dN^2|}{\min|dC/dN|}\\
&\leq N^{\text{cyc}}_{\max}
      \frac{\max|d^2C/dN^2|}{\min|dC/dN|}.
\end{aligned}
\label{eq:price-bound}
\end{equation}
POUM overprices throughput when $|dC/dN|$ decreases across
both days and underprices it when $|dC/dN|$ increases. Table~\ref{tab:poum-bound} reports the second bound in
\eqref{eq:price-bound} to the nearest 0.01 percentage point. Thus, $N=0$ corresponds to a new BESS that
may undergo up to $N^{\text{cyc}}_{\max}$ equivalent
full cycles during its first operation day. The bound
at initialization is conservative, as the preceding
day's cycling is zero.

\begin{table}[!t]
\caption{Upper Bound on the Relative Error of the POUM
Degradation Coefficient}
\label{tab:poum-bound}
\centering
\begin{tabular}{rcc}
\toprule
\textbf{Cumulative cycles} & \textbf{0.25C} & \textbf{1C}\\
$N$ & $N^{\text{cyc}}_{\max}=3$ & $N^{\text{cyc}}_{\max}=12$\\
\midrule
0    & 0.82\% & 3.35\% \\
100  & 0.84\% & 3.53\% \\
200  & 0.85\% & 3.56\% \\
300  & 0.84\% & 3.52\% \\
500  & 0.72\% & 3.05\% \\
1000 & 0.05\% & 0.22\% \\
2000 & 0.07\% & 0.28\% \\
3000 & 0.04\% & 0.18\% \\
4000 & 0.07\% & 0.29\% \\
5000 & 0.04\% & 0.15\% \\
6000 & 0.15\% & 0.61\% \\
\bottomrule
\end{tabular}
\end{table}

The nonmonotonic behavior of the relative error
bound follows from \eqref{eq:price-bound}, which
depends on the ratio of the maximum absolute second
derivative to the minimum absolute first derivative
of the degradation function. During the first 200
cycles, the absolute first derivative decreases
proportionally faster than the absolute second
derivative, resulting in a slight increase in the
relative error bound. Subsequently, the degradation
curve becomes approximately linear, substantially
reducing the bound, before its curvature increases
again toward the end of the BESS lifetime.

\subsection{Impact on Daily Operating Cost}

Assume that both daily problems are solved to optimality
with the same initial state and feasible set. Only the
degradation charge in \eqref{eq:objective_function} differs.
Let $\Delta\mathcal{O}_d$ denote the cost of the POUM dispatch
minus the minimum daily cost, both evaluated using
\eqref{eq:cycle-aging}. Define the signed pricing error as the POUM charge minus the
exact charge. By POUM optimality, $\Delta\mathcal{O}_d$ is at
most the signed error at the nonlinear optimum minus that at
the POUM optimum. After $t$ cycles on day $d$, the marginal
capacity loss differs from the previous day's average by at
most $(N^{\text{cyc}}_{d-1}/2+t)\max|d^2C/dN^2|$. Integrating
this nonnegative bound over the full daily range covers the
interval between the two dispatches' cycle counts. Converting
capacity loss to cost using \eqref{eq:degradation-coefficient}
and applying \eqref{eq:daily-cycle-bound} yields
\begin{equation}
\begin{aligned}
0\leq\Delta\mathcal{O}_d
&\leq \frac{E^{\text{rated}}C^{\text{penalty}}}{100}
      \max\left|\frac{d^2C}{dN^2}\right|\\
&\quad\times\int_0^{N^{\text{cyc}}_{\max}}
       \left(\frac{N^{\text{cyc}}_{d-1}}{2}+t\right)dt\\
&\leq \frac{E^{\text{rated}}C^{\text{penalty}}}{100}
      \big(N^{\text{cyc}}_{\max}\big)^2
      \max\left|\frac{d^2C}{dN^2}\right|.
\end{aligned}
\label{eq:poum-cost-bound}
\end{equation}
Substituting \eqref{eq:daily-cycle-bound} into
\eqref{eq:poum-cost-bound} gives
\begin{equation}
\Delta\mathcal{O}_d
\leq \frac{(12\,\mathrm{h})^2}{100}\,
C^{\text{penalty}}\frac{(P^{\max})^2}{E^{\text{rated}}}
\max\left|\frac{d^2C}{dN^2}\right|.
\label{eq:poum-cost-bound-power}
\end{equation}

The global maximum of $|d^2C/dN^2|$ on $[0,6147]$ is
$7.492\times10^{-5}$. With this maximum and fixed
$E^{\text{rated}}$, the bound scales quadratically with C-rate
for fixed $C^{\text{penalty}}$, and cubically under
\eqref{eq:penalty-cost} for fixed BESS CAPEX and
$L_{\text{expected}}$.

For every \$10,000/MWh of $C^{\text{penalty}}$, replacing
POUM with exact nonlinear pricing can save at most \$0.27 per day for a 1~MW/4~MWh
BESS and \$4.32 for a 4~MW/4~MWh BESS. At $N=1000$,
the local bounds fall to \$0.0022 and \$0.042, respectively,
rounded upward. These bounds exclude PWL and LNN
approximation errors and differences in states accumulated over
successive days.

\section{Results}
\label{sec:results}

All optimizations are solved on a Microsoft Surface 5 laptop, equipped with a 12th-generation
Intel\textsuperscript{\textregistered} Core\textsuperscript{TM} i7-1255U
processor (2.60~GHz), 32.0~GB of RAM, and Windows~11 Enterprise. The optimization problem introduced in Section~\ref{sec:framework} is executed over a 15-year horizon in both the daily and batch modes. The choice of 15 years is based on the BESS expected end-of-life (EoL), as discussed in \cite{grimaldi2025wind}. The exogenous data, such as the electricity demand and solar PV output, are assumed to be identical for each year of the operation horizon. In addition, the study does not model the power flow constraints and does not account for load, PV, or price uncertainty. As these assumptions will equally impact the BESS operation across degradation models, and considering the nearly-identical performance of these models as shown later in this Section, the absence of such complexities is not expected to have a meaningful impact on the findings. The optimization problem is formulated over 8 different BESS power and energy ratings: capacities of $\{1, 2, 4, 8\}$ in MWh at a C-rate of 0.25 and $\{1, 2, 3, 4\}$ at a C-rate of 1. 

The section first discusses the tractability of the original non-linear problem integrating the polynomial BESS degradation function presented in \eqref{eq:cycle-aging}. This is then followed by providing the result of optimization linearized through the methods discussed in Section~\ref{sec:bess_degradation} over the 15-year horizon in both the daily and batch modes; results include the BESS EoL and total operation cost. Subsequently, various observations obtained from the optimization solution are discussed in detail, including the impact of linearization techniques on the BESS performance, degradation, and total operating costs. 

\subsection{Nonlinear Problem Tractability}


As the first step, the nonlinear degradation polynomial was embedded directly into the optimization problem and was attempted to be solved with three different non-linear solvers, SCIP, IPOPT, and Gurobi\cite{gurobi,scip10,wachter2006ipopt}. All solvers failed to make progress in the batch mode, and some made limited progress in daily model, with the maximum being only 60 days, showing the computational intractability of the nonlinear degradation model under normal conditions\footnote{Proprietary solvers combined with higher computation power or advanced decomposition/parallelization techniques may be able to solve the problem. However, this is beyond the scope of this paper and regardless, supports the efforts for developing and benchmarking high-fidelity linearization techniques.} and motivating the three alternative approaches in this study. For brevity, the output of the optimization problems for solved days is not included here, considering that the limited number of days prevents a meaningful comparison.

\subsection{Linearized Optimization Solution}

All linearized MILP formulations were solved using CPLEX. Note that the daily optimization mode includes all three proposed approaches (POUM, PWL, LNN), while the batch mode includes only PWL and LNN because POUM is sequential and needs daily updates. The evaluation procedure is identical among the competing methods. First, the optimal BESS schedules are obtained using each method. Second, the actual capacity trajectory, degradation penalty, and operating costs are obtained by plugging the optimal dispatches into the original nonlinear degradation function.

\begin{figure*}[!t]
    \centering

    \begin{subfigure}[b]{0.75\textwidth}
        \centering
        \includegraphics[width=\textwidth]{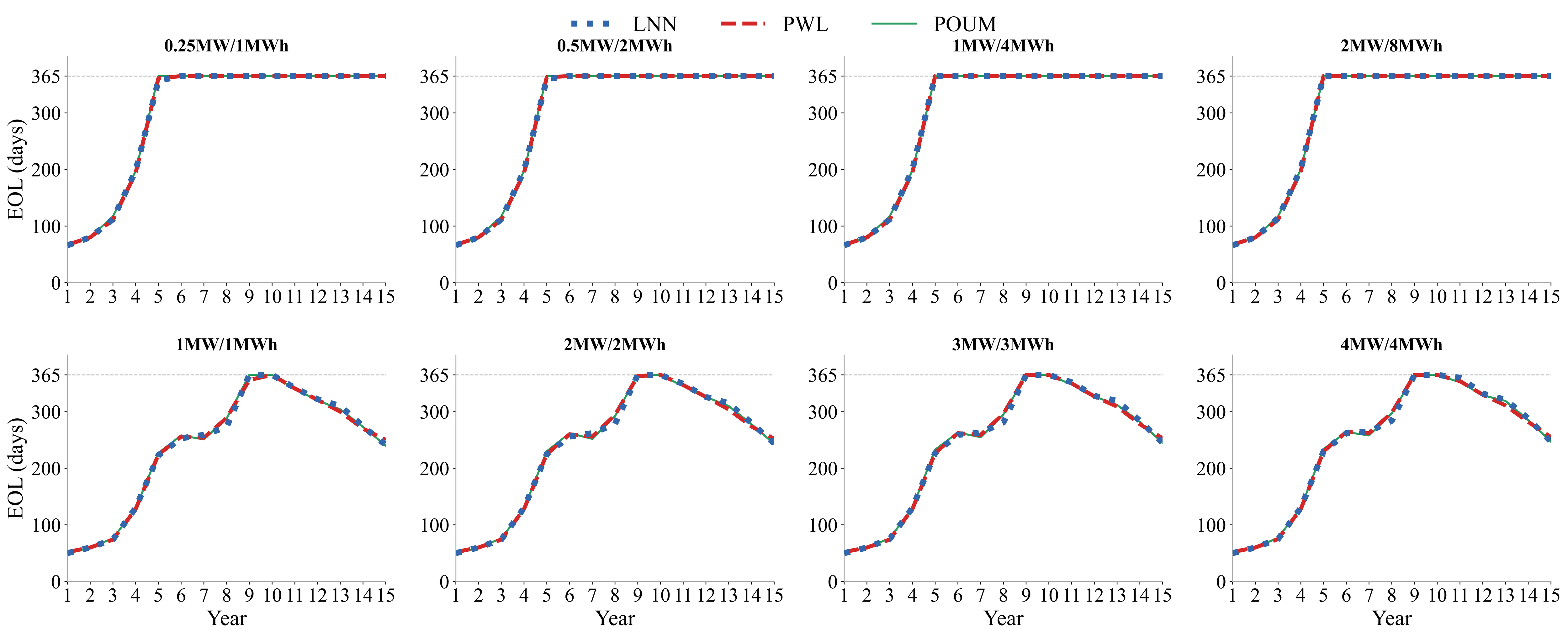}
        \caption{Daily degradation model}
        \label{fig:daily}
    \end{subfigure}

    \vspace{0.5cm}

    \begin{subfigure}[b]{0.75\textwidth}
        \centering
        \includegraphics[width=\textwidth]{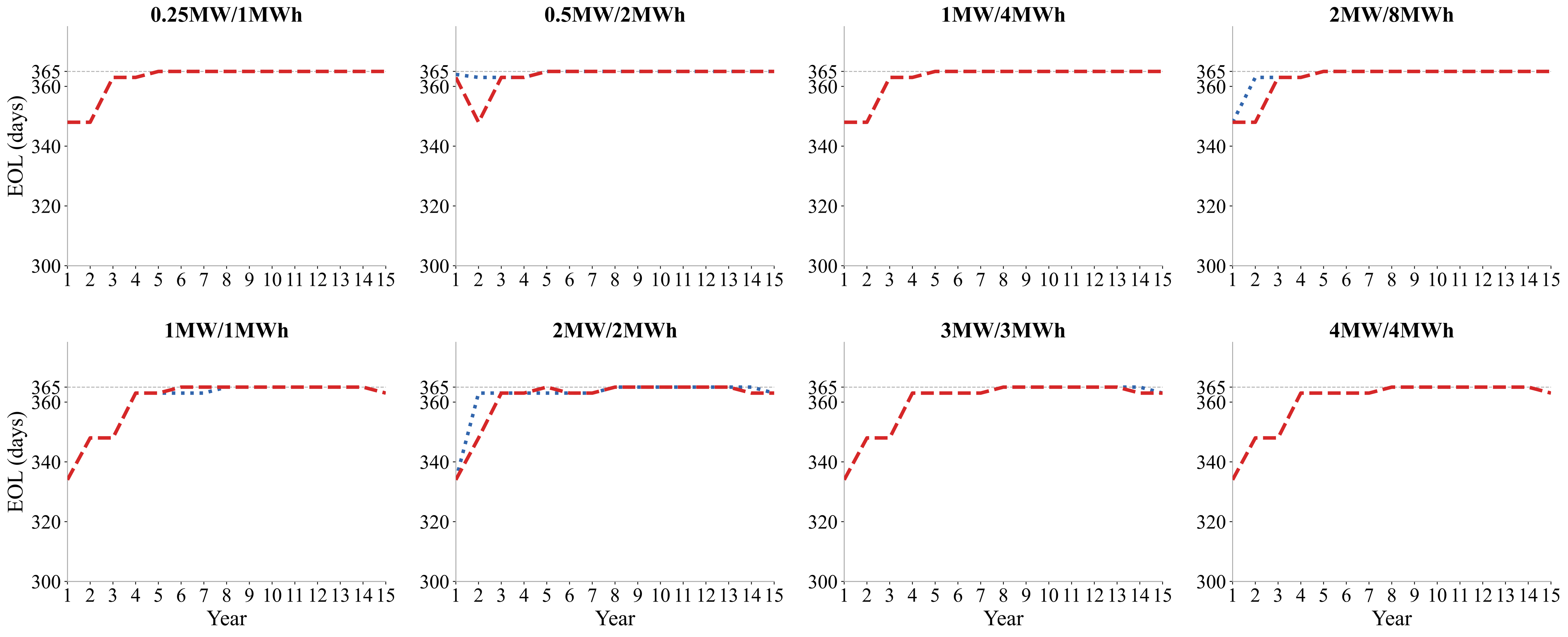}
        \caption{Batch degradation model}
        \label{fig:batch}
    \end{subfigure}

    \captionsetup{justification=centering}

    \caption{EoL for each method and BESS configuration.}
    \label{fig:EoL}
\end{figure*}

The 15-year total operating costs for every method, BESS configuration, and both C-rate scenarios are reported in Tables~\ref{tab:opex_daily} and~\ref{tab:opex_batch}; the EoL curves are shown in Fig.~\ref{fig:EoL}; and the representative year-by-year saving breakdown is provided in Table~\ref{tab:saving}. In addition, the runtime of degradation integration approaches is mentioned in Table~\ref{tab:method_runtime}.

\subsection{Operation Cost Analysis}

The key observation is that, for a given BESS size and optimization mode (daily or batch), all degradation models return practically the same operation cost, with the highest percentage difference being 0.029\% in the daily-mode and for the BESS size of 2MW/8MWh. This pattern is uniform across the daily and batch modes and all BESS sizes as presented in Tables~\ref{tab:opex_daily} and~\ref{tab:opex_batch}.

\begin{table}[!t]
\centering
\caption{15-Year Total Operating Cost: Daily Optimization}
\label{tab:opex_daily}
\begin{tabular}{l rrr}
\hline
\textbf{BESS Configuration} & \textbf{LNN Daily} & \textbf{PWL Daily} & \textbf{POUM Daily} \\
\hline
\multicolumn{4}{l}{C-rate 0.25} \\
\quad 0.25MW\_1MWh & 57,669,741 & 57,668,909 & 57,667,618 \\
\quad 0.5MW\_2MWh  & 56,556,296 & 56,554,551 & 56,552,173 \\
\quad 1MW\_4MWh    & 54,336,970 & 54,334,865 & 54,329,253 \\
\quad 2MW\_8MWh    & 49,921,803 & 49,919,642 & 49,907,234 \\
\hline
\multicolumn{4}{l}{C-rate 1} \\
\quad 1MW\_1MWh    & 57,475,312 & 57,476,101 & 57,473,647 \\
\quad 2MW\_2MWh    & 56,161,587 & 56,162,303 & 56,156,684 \\
\quad 3MW\_3MWh    & 54,847,652 & 54,849,786 & 54,839,698 \\
\quad 4MW\_4MWh    & 53,530,050 & 53,531,911 & 53,524,323 \\
\hline
\end{tabular}
\end{table}

\begin{table}[!t]
\centering
\caption{15-Year Total Operating Cost: Batch Optimization (CAD)}
\label{tab:opex_batch}
\begin{tabular}{l rr}
\hline
\textbf{BESS Configuration} & \textbf{LNN Batch} & \textbf{PWL Batch} \\
\hline
\multicolumn{3}{l}{C-rate 0.25} \\
\quad 0.25MW\_1MWh & 57,380,259 & 57,381,659 \\
\quad 0.5MW\_2MWh  & 56,095,734 & 56,095,682 \\
\quad 1MW\_4MWh    & 53,534,461 & 53,531,359 \\
\quad 2MW\_8MWh    & 48,436,862 & 48,431,882 \\
\hline
\multicolumn{3}{l}{C-rate 1} \\
\quad 1MW\_1MWh    & 57,001,221 & 57,000,994 \\
\quad 2MW\_2MWh    & 55,342,202 & 55,338,770 \\
\quad 3MW\_3MWh    & 53,689,322 & 53,685,720 \\
\quad 4MW\_4MWh    & 52,046,487 & 52,040,812 \\
\hline
\end{tabular}
\end{table}

\subsection{End-of-Life Behavior}

Similar to the operation costs, the linearization methods demonstrate no meaningful difference in the BESS EoL across the scenarios. That said, the EoL trajectories, plotted for every method and configuration in Fig.~\ref{fig:EoL}, show a strong dependence on C-rate and optimization mode, and comparatively little dependence on energy rating for similar C-rates. 

\begin{figure}[t!]
    \centering
    \includegraphics[width=0.3\textwidth]{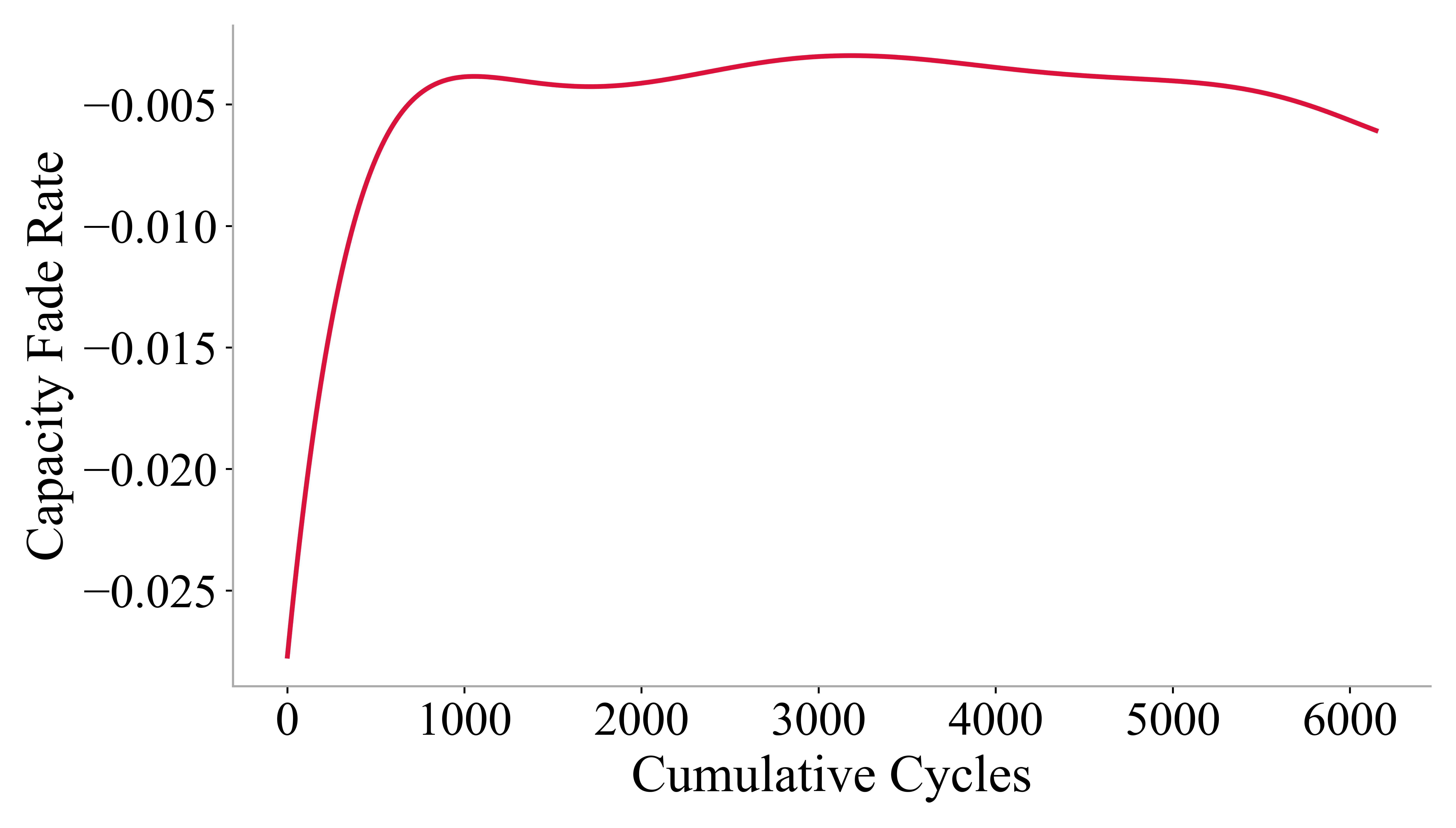}
    \caption{Derivative of polynomial degradation function.}
    \label{fig:derivative}
\end{figure}

In the daily optimization mode, the EoL behavior considerably depends on the C-rate. This is due to the slope of the degradation curve leading to different marginal capacity loss per cycle across the C-rates, as seen in Fig.~\ref{fig:derivative}. This figure shows the first derivative of the polynomial degradation function, \eqref{eq:cycle-aging}; the slope variations explain the EoL behavior observed in the daily optimization and a high C-rate BESS. In general, a higher absolute value of the slope leads to higher marginal capacity loss per cycle, and vice versa. Thus, the BESS reaches its EoL prematurely at cycling ranges with a higher slope, explaining the variations in the BESS EoL.

On the other hand, as Fig.~\ref{fig:EoL}(b) shows, batch optimization achieves consistently higher EoL than daily optimization, staying near 365-day operation from the first year. This is because the look-ahead optimizer keeps the annual cap constraint from binding prematurely, avoiding low-profit but degradation-costly arbitrage. 

Some minor discrepancies in the EoL behavior between PWL and NN can be observed in Fig.~\ref{fig:EoL}(b), which are attributed to solver numerical tolerances rather than a structural difference between the two methods. For example, in the 0.5~MW/2~MWh configuration, the EoL of LNN occurs 18 days after that of PWL. This is because, near the end of life, the remaining battery capacity loss slows down toward the 96\%, decreasing by only fractions of a percent per day (e.g., from 96.02\% to 96.00\%). During this period the battery is practically at its EoL capacity but has not satisfied the threshold, so the battery sees negligible further utilization while EoL keeps increasing. Consequently, despite the difference in the EoL, the resulting difference in operating cost is negligible, as observed in Tables~\ref{tab:opex_daily} and \ref{tab:opex_batch}.

\subsection{Role of Degradation in Operation Costs}

Given that the three linearization methods produce nearly identical operation costs and EoL behavior, it is also insightful to study the impact of BESS degradation behavior on the optimization performance. As can be observed in Tables~\ref{tab:opex_daily} and~\ref{tab:opex_batch}, batch optimization consistently achieves lower 15-year operating costs than daily optimization across every configuration and model. The magnitude of the advantage also scales with the BESS size. These observations are expected and are due to the differences in the look-ahead window; the BESS degradation behavior plays no significant role. On the other hand, a comparison within the daily mode and across C-rate is more nuanced. For this paper's test system and load and electricity price behavior, it is observed that a higher C-rate is advantageous when the BESS energy capacity is low. For example. the operating cost is lower for 1MW/ 1MWh and 2MW/ 2MWh vs 0.25MW/ 1MWh and 0.5MW/ 2MWh as BESS with higher rated power can exchange more energy, leading to more arbitrage profit. However, low C-rate is favored at higher BESS sizes. For example, comparing 3MW/ 3MWh and 4MW/ 4MWh vs 1MW/ 4MWh and 2MW/ 8MWh, it can be observed that the operating cost is lower for the latter pair. This is due to the fact that the BESS with a lower C-rate happens to exhibit a performance on this test system and load and price profiles that is more optimal, due to the lower power rating impeding premature BESS degradation.

The impact of degradation on operation costs is more evident in the annual daily-vs-batch savings, as reported in Table~\ref{tab:saving}. For brevity, this table reports the values for two representative configurations, 0.25~MW/1~MWh and 1~MW/1~MWh, but others follow the same behavior. In both cases, the annual saving is largest early in the horizon, i.e., \$43.3k in Year~1 for the 0.25~MW/1~MWh system and \$47.9k in the same year for the 1~MW/1~MWh system. This is due to the fact that the degradation curve is steepest early in the horizon, as shown in Fig.~\ref{fig:derivative}, and the batch optimizer's ability to look ahead and spend the costly degradation budget on days with the highest load and/or price fluctuation is most valuable. As the battery ages and the curve flattens, degradation becomes cheaper per cycle, and thus both optimizers can perform more cycles before hitting the annual capacity constraint; consequently, the difference in their operational costs becomes smaller. For the 0.25~MW/1~MWh system the annual saving accordingly collapses from \$46.2k in Year~3 to \$11.0k in Year~5, then stabilizes near \$10.5k for the remainder of the horizon. As can be observed, past the early years the batch advantage largely disappears, and the two modes behave almost identically. For the 1~MW/1~MWh case, the savings also decay throughout the middle years, from \$61.9k in Year~4 down to about \$11.2k in Year~9. However, it rises from roughly Year~10 onward, reaching \$28.9k by Year~15. This observation coincides precisely with the point at which the daily EoL for C-rate of 1 begins to shrink, as discussed in the previous Subsection. The savings trajectory thus results from the interaction between the shape of the degradation curve, the load and price profiles, and the foresight horizon. The batch advantage is greatest whenever the marginal cost of a cycle is changing fastest.

\begin{table}[!t]
\centering
\caption{Annual Operating Cost Savings (Daily $-$ Batch)
in CAD}
\label{tab:saving}
\footnotesize
\setlength{\tabcolsep}{3pt}
\begin{tabular}{@{}rrr@{\quad}rrr@{\quad}rrr@{}}
\toprule
\textbf{Yr.} & \textbf{0.25C} & \textbf{1C} &
\textbf{Yr.} & \textbf{0.25C} & \textbf{1C} &
\textbf{Yr.} & \textbf{0.25C} & \textbf{1C} \\
\cmidrule(r){1-3}
\cmidrule(lr){4-6}
\cmidrule(l){7-9}
1 & 43,349 & 47,873 &  6 & 10,800 & 32,031 & 11 & 10,579 & 12,431 \\
2 & 45,437 & 53,788 &  7 & 10,744 & 29,130 & 12 & 10,350 & 15,703 \\
3 & 46,212 & 60,651 &  8 & 10,692 & 26,124 & 13 & 10,580 & 17,197 \\
4 & 37,465 & 61,912 &  9 & 10,613 & 11,177 & 14 & 10,545 & 23,510 \\
5 & 11,014 & 42,433 & 10 & 10,621 & 11,185 & 15 & 10,480 & 28,947 \\
\bottomrule
\end{tabular}
\end{table}

\subsection{Computation Time}

Table~\ref{tab:method_runtime} compares the three methods for
the 1~MW/4~MWh BESS over 15 years of daily optimization.
POUM, which updates the degradation coefficient outside the
MILP, takes 83\% of PWL and 65\% of the
LNN computation times, respectively. This is a considerable computational time saving considering the negligible difference between the three methods' performance. Employing unnecessarily complex
optimization models leads to avoidable energy consumption, particularly
when deployed at scale in power system planning studies
and routinely executed in control rooms. 

\begin{table}[!t]
\caption{Runtime for
15 Years of Daily Optimization (1~MW/4~MWh)}
\label{tab:method_runtime}
\centering
\footnotesize
\begin{tabular}{lrrr}
\toprule
\textbf{Method} & \textbf{Runtime} (s)\\
\midrule
POUM & 1,265\\
PWL  & 1,531\\
LNN  & 1,946\\
\bottomrule
\end{tabular}
\end{table}

\subsection{Sensitivity to PWL Fidelity}
\label{sec:sensitivity}
 
The results presented in the previous section were obtained for daily PWL with 18 segments. To assess whether this fidelity is necessary for the observed equivalence in operating cost, a sensitivity analysis is conducted for the 1~MW/4~MWh configuration in daily mode. Two PWL configurations (5 and 18 segments) are evaluated in terms of operating cost, MAPE, and computation time. As reported in Table~\ref{tab:pwl_sens}, the operating cost is marginally sensitive to PWL segments; the 5-segment model raises the 15-year cost by 0.061\% relative to the 18-segment model. The runtime shows a slight sensitivity to the number of segments. Considering the negligible impact on the computation time, the number of segments can be chosen on accuracy alone.

\subsection{Impact of Degradation Coefficient Bias on Operating Costs}
\label{sec:bias}
 
To empirically verify that an error in the degradation coefficient, as bounded in Section~\ref{sec:poum_analysis}, has limited operational impact, we add a bias to the degradation coefficient of the daily PWL model for the 1~MW/4~MWh configuration and observe the change in the 15-year operating cost. The coefficient is scaled as
\begin{equation}
\xi^{\text{deg}}_{d,\pm} = \left(1 \pm \beta\right)\xi^{\text{deg}}_{d},
\label{eq:bias}
\end{equation}
where $\beta$ is the relative bias, and the positive and negative signs denote over- and under-pricing of degradation, respectively. The resulting costs are given in Table~\ref{tab:bias}.
 
As shown in Table~\ref{tab:bias}, the impact is almost negligible: the cost rises by only \$141 (0.0003\%) for the positive bias and \$679 (0.0012\%) for the negative bias. Both signs increase the cost, consistent with the unbiased coefficient being the correct price of degradation, and under-pricing is the more costly. These changes are far below the upper bound on the POUM coefficient error reported in Table~\ref{tab:poum-bound}, which explains why POUM, with its one-day lagged coefficient, and the PWL and LNN models yield near-identical operating costs.

\begin{table}[!t]
\caption{Daily PWL Sensitivity (1~MW/4~MWh)}
\label{tab:pwl_sens}
\centering
\footnotesize
\setlength{\tabcolsep}{4pt}
\begin{tabular}{lcc}
\toprule
\textbf{Metric} & \textbf{5 seg.} & \textbf{18 seg.} \\
\midrule
Cost (\$)                & 54,368,189 & 54,334,865 \\
Gap vs.\ 18 seg.         & +0.061\%    & --         \\
MAPE (\%)                & 0.265       & 0.031      \\
Runtime (s)              & 1,470     & 1,531    \\
\bottomrule
\end{tabular}
\end{table}
 
\begin{table}[!t]
\caption{Effect of Coefficient Bias on Daily PWL (1~MW/4~MWh)}
\label{tab:bias}
\centering
\footnotesize
\begin{tabular}{lcc}
\toprule
\textbf{Case} & \textbf{15-yr cost (\$)} & \textbf{Change vs.\ unbiased} \\
\midrule
Unbiased PWL (18 seg.) & 54,334,865 & --        \\
Positive bias          & 54,335,006 & +0.0003\% (+\$141) \\
Negative bias          & 54,335,544 & +0.0012\% (+\$679) \\
\bottomrule
\end{tabular}
\end{table}

\section{Conclusion}
 
This paper benchmarks POUM, PWL, and LNN for incorporating a nonlinear cycle-aging BESS degradation model into MILP-based microgrid operation optimization, evaluated across multiple BESS sizes and C-rates using real data. Results demonstrate that all three methods produce nearly identical operating costs and BESS EoL behavior. Consequently, the choice of degradation model reduces to its complexity and computation time. For daily optimization, POUM is recommended for its obviously simpler optimization structure. For batch optimization, the choice depends on the complexity of PWL vs. LNN with no specific advantage that can be generalized across degradation models; the choice depends on model complexity and the linearization accuracy. 

The findings are conditional on the adopted degradation model, in which capacity depends only on cumulative equivalent full cycles. These may not hold for multivariate degradation models that depend on variables such as the depth of discharge, state of charge, temperature, or C-rate~\cite{Xu2018}. The conclusions of this paper should not be extrapolated without further study. Future work will extend this study to alternative high-fidelity non-linear degradation models.\\

\noindent\textbf{Git Repository: The study code and data can be found at}: \url{https://github.com/DGRILab/BESS-Degradation-Studies}

\bibliographystyle{IEEEtran}
\bibliography{refs}

\end{document}